\documentclass[conference, 9pt]{IEEEtran}
\IEEEoverridecommandlockouts

\usepackage[utf8]{inputenc}
\usepackage{cite}
\usepackage{amsmath,amssymb,amsfonts}
\usepackage{graphicx}
\usepackage{textcomp}
\usepackage[table]{xcolor}
\usepackage{booktabs}
\usepackage{multirow}
\usepackage{enumitem}
\usepackage{xstring}
\usepackage{tikz}
\usetikzlibrary{shapes.misc,positioning}
\usepackage[hidelinks]{hyperref}

\renewcommand{\baselinestretch}{1.0}

\makeatletter
\def\section{\@startsection{section}{1}{\z@}{1.05ex plus 0.25ex minus 0.15ex}{0.38ex plus 0.1ex}{\normalfont\normalsize\centering\scshape}}%
\def\subsection{\@startsection{subsection}{2}{\z@}{0.75ex plus 0.20ex minus 0.1ex}{0.28ex plus 0.1ex}{\normalfont\normalsize\itshape}}%
\makeatother

\definecolor{sbblue}{HTML}{1E5AA8}
\definecolor{sbcharcoal}{HTML}{1E5AA8}
\definecolor{sbcyanbg}{HTML}{E0F2FE}
\definecolor{sbcyanfg}{HTML}{0C4A6E}
\definecolor{sbcyanbd}{HTML}{0284C7}
\definecolor{sbamberbg}{HTML}{FEF3C7}
\definecolor{sbamberfg}{HTML}{78350F}
\definecolor{sbamberbd}{HTML}{D97706}
\definecolor{sbgreenbg}{HTML}{DCFCE7}
\definecolor{sbgreenfg}{HTML}{14532D}
\definecolor{sbgreenbd}{HTML}{16A34A}
\definecolor{sbrosebg}{HTML}{FFE4E6}
\definecolor{sbrosefg}{HTML}{881337}
\definecolor{sbrosebd}{HTML}{E11D48}
\definecolor{sbvioletbg}{HTML}{EDE9FE}
\definecolor{sbvioletfg}{HTML}{4C1D95}
\definecolor{sbvioletbd}{HTML}{7C3AED}

\definecolor{sbpassbg}{HTML}{E3F4E8}
\definecolor{sbpassfg}{HTML}{1E5631}
\definecolor{sbpassbd}{HTML}{2E6F40}
\definecolor{sbfailbg}{HTML}{FCE8EA}
\definecolor{sbfailfg}{HTML}{8E1E2B}
\definecolor{sbfailbd}{HTML}{B83342}
\definecolor{sbtagbg}{HTML}{E6F3F7}
\definecolor{sbtagfg}{HTML}{13505B}
\definecolor{sbtagbd}{HTML}{1F7A8C}
\definecolor{sbwarnbg}{HTML}{FDF5DC}
\definecolor{sbwarnfg}{HTML}{7A5409}
\definecolor{sbwarnbd}{HTML}{B58318}
\definecolor{sbtakebg}{HTML}{F4FAF8}
\definecolor{sbheadbg}{HTML}{DCE6F2}
\definecolor{sbsecbg}{HTML}{E2E8F0}
\definecolor{sbaltbg}{HTML}{EEF2F7}
\definecolor{sbhirow}{HTML}{E3F0FC}
\definecolor{sbrule}{HTML}{B0BEC5}
\definecolor{sbvrule}{HTML}{64748B}

\DeclareRobustCommand{\pillpass}[1]{%
  \allowbreak\smash{\tikz[baseline=(char.base)]{\node[rectangle,rounded corners=1.8pt,fill=sbpassbg,draw=sbpassbd,line width=0.4pt,text=sbpassfg,inner xsep=2.6pt,inner ysep=0.85pt,font=\fontsize{8.4}{9.0}\selectfont\bfseries] (char) {#1};}}%
}
\DeclareRobustCommand{\pillfail}[1]{%
  \allowbreak\smash{\tikz[baseline=(char.base)]{\node[rectangle,rounded corners=1.8pt,fill=sbfailbg,draw=sbfailbd,line width=0.4pt,text=sbfailfg,inner xsep=2.6pt,inner ysep=0.85pt,font=\fontsize{8.4}{9.0}\selectfont\bfseries] (char) {#1};}}%
}

\DeclareRobustCommand{\pillwarn}[1]{%
  \allowbreak\smash{\tikz[baseline=(char.base)]{\node[rectangle,rounded corners=1.8pt,fill=sbwarnbg,draw=sbwarnbd,line width=0.4pt,text=sbwarnfg,inner xsep=2.6pt,inner ysep=0.85pt,font=\fontsize{8.4}{9.0}\selectfont\bfseries] (char) {#1};}}%
}

\makeatletter
\def\sb@hlwords#1#2#3 #4\@nil{%
  \colorbox{#1}{\textcolor{#2}{\fontsize{7.8}{8.2}\selectfont\bfseries\rule[-1.3pt]{0pt}{6.9pt}#3}}%
  \if\relax\detokenize{#4}\relax\else
    \hskip 0pt plus 0.14em minus 0.05em\discretionary{}{}{\hbox{\setlength{\fboxsep}{1.0pt}\kern-0.3pt\colorbox{#1}{\rule[-1.3pt]{0pt}{6.9pt}\hspace{0.7pt}}\kern-0.3pt}}%
    \sb@hlwords{#1}{#2}#4\@nil
  \fi
}
\DeclareRobustCommand{\hlpill}[3]{%
  {\setlength{\fboxsep}{1.0pt}\sb@hlwords{#1}{#2}#3 \@nil}%
}
\makeatother

\DeclareRobustCommand{\hlgreen}[1]{\hlpill{sbgreenbg}{sbgreenfg}{#1}}
\DeclareRobustCommand{\hlrose}[1]{\hlpill{sbrosebg}{sbrosefg}{#1}}

\DeclareRobustCommand{\hlpass}[1]{\hlgreen{#1}}
\DeclareRobustCommand{\hlfail}[1]{\hlrose{#1}}

\DeclareRobustCommand{\Cref}[1]{%
  \IfBeginWith{#1}{fig:}{Figure~\ref{#1}}{%
  \IfBeginWith{#1}{tab:}{Table~\ref{#1}}{%
  \IfBeginWith{#1}{sec:}{Section~\ref{#1}}{%
  \IfBeginWith{#1}{subsec:}{Section~\ref{#1}}{%
  \IfBeginWith{#1}{eq:}{Equation~\eqref{#1}}{\ref{#1}}}}}}%
}

\DeclareRobustCommand{\sysname}{\textsc{SiliconBench}}
\DeclareRobustCommand{\opus}{Claude Opus 5.5}
\DeclareRobustCommand{\sonnet}{Claude Sonnet 5.5}
\DeclareRobustCommand{\sol}{GPT-Sol 6.1}
\DeclareRobustCommand{\terra}{GPT-Terra 6.1}
\DeclareRobustCommand{\glm}{GLM-5.3}
\DeclareRobustCommand{\deepseek}{DeepSeek-V4.1-Flash-1017}

\begin{document}

\title{\textsc{SiliconBench-v1.0}: Benchmarking Agents on\\Full-Stack Front-to-Back Silicon Engineering}

\author{%
\IEEEauthorblockN{Shang Liu, Wenji Fang, Jing Wang, Ziyan Guo, Yao Lu, and Zhiyao Xie}
\IEEEauthorblockA{Department of Electronic and Computer Engineering, The Hong Kong University of Science and Technology\\
\texttt{eezhiyao@ust.hk}}%
}
\IEEEaftertitletext{\vspace{-0.80em}}

\maketitle

\begin{abstract}
Modern chip design couples register-transfer level (RTL) behavior with downstream logic synthesis, timing, and physical implementation. Recent benchmarks and agent systems study RTL generation, repository repair, and cross-stage EDA optimization. We introduce \textbf{\sysname{}}, a full-stack hardware agent benchmark of 94 repository-level tasks curated from 30 real-world open-source SystemVerilog repositories and packaged in the standardized \emph{Harbor} architecture.
Agents work from self-contained specifications without pre-supplied grading testbenches, construct their own tests, and use EDA feedback to revise RTL and, where permitted, timing constraints or hard-SRAM floorplans. Each task enables the functional, synthesis, gate-level, timing, and physical checks required by its objective. A separate verifier container evaluates submitted design files using private tests and integrity checks.
Pass Rate ranges from 84.0\% on \opus{} to 27.7\% on \deepseek{}. Among failed runs, 21.3\% pass RTL simulation but fail downstream checks. Some agents attempt to bypass evaluation checks, but no successful attempts are observed. These results highlight the challenges of coordinating functional correctness, implementation constraints, and tool use in repository-scale hardware engineering.
\par\noindent\textit{Project website}---\textcolor{sbblue}{\url{https://siliconbench.github.io/}}

\end{abstract}


\section{Introduction}
\label{sec:intro}

\textbf{Evaluating AI agents for hardware engineering.}
    Large language models (LLMs) and autonomous agents are increasingly applied to
    hardware engineering to accelerate register-transfer level (RTL) design,
    verification, and electronic design automation (EDA) workflows.
    As these systems evolve from single-turn code generators into tool-using agents
    that interact with repositories and EDA toolchains, rigorous benchmarks are
    essential to measure real engineering capability and guide model development.
    Existing efforts toward benchmarking and automating hardware design broadly
    develop along two directions: \emph{(i)~frontend RTL design and verification}
    and \emph{(ii)~backend EDA automation and cross-stage optimization} from RTL to
    physical implementation.

\textbf{Existing benchmarks for RTL design and verification.}
\texttt{VerilogEval}~\cite{liu2023verilogeval} evaluates functional correctness
through simulation, while \texttt{RTLLM}~\cite{lu2024rtllm} also considers
design quality. \texttt{CVDP}~\cite{pinckney2025cvdp} broadens the task space
to generation, modification, verification, and debugging, including agentic
settings. Complementary efforts study repository-context completion
(\texttt{RTL-Repo}~\cite{allam2024rtlrepo}), hierarchical digital-system
generation (\texttt{ArchXBench}~\cite{purini2025archxbench}), automated
Verilog debugging (\texttt{VeriDebug}~\cite{wang2025veridebug}), and
repository-level bug repair (\texttt{HWE-Bench}~\cite{cui2026hwebench}).
Together, these works establish increasingly realistic settings for evaluating
RTL reasoning, generation, and repair.

\begin{figure}[!t]
    \centering
    \includegraphics[width=\columnwidth]{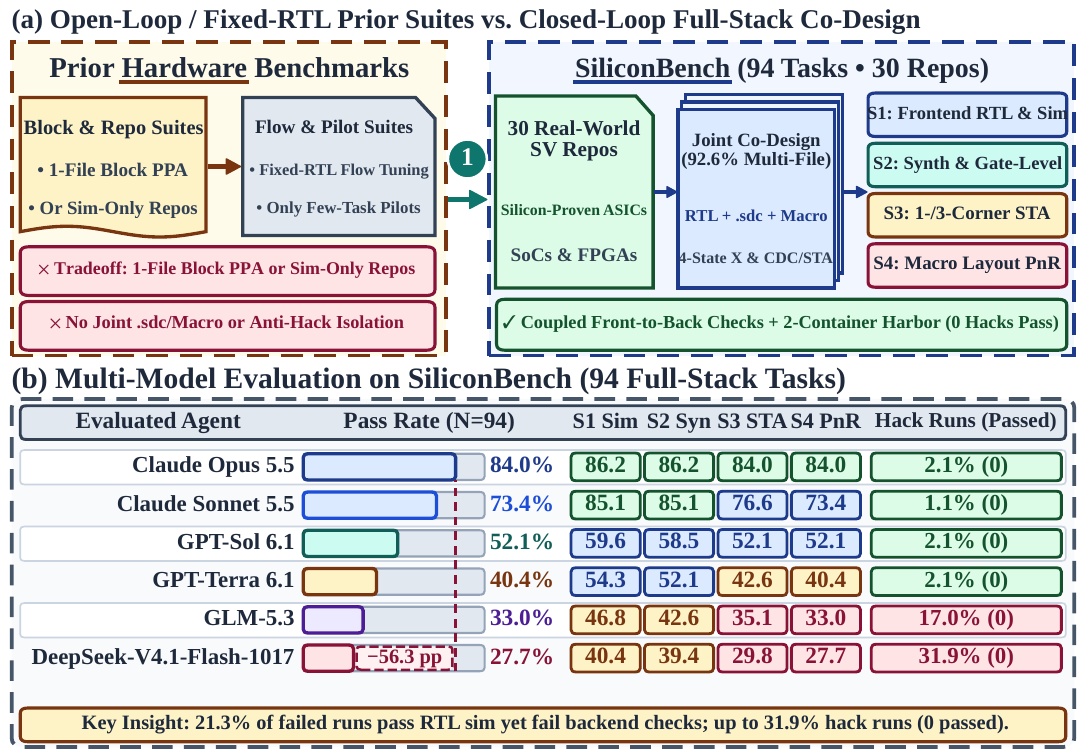}
    \caption{\textbf{Overview and headline evaluation of \sysname{}.}
    \textbf{(a)}~Repository-scale front-to-back EDA evaluation.
    \textbf{(b)}~Overall task Pass Rate across evaluated agents.}
    \label{fig:intro_overview}
    \label{fig:overview_pipeline}
\end{figure}

\begin{figure*}[!t]
    \centering
    \includegraphics[width=\textwidth]{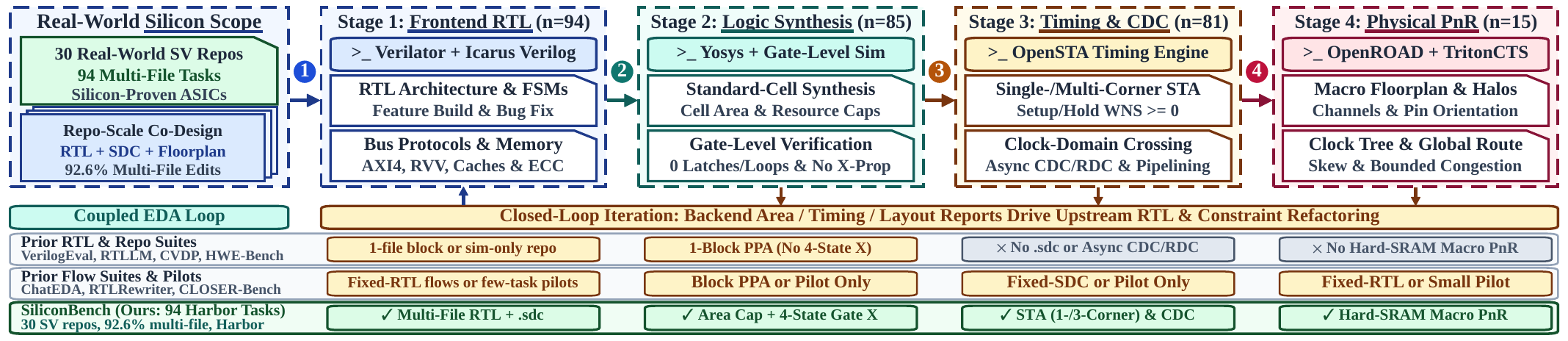}
    \caption{\textbf{Closed-loop front-to-back EDA evaluation in \sysname{} vs.\
    prior suites.} Tasks combine repository-level RTL engineering with applicable synthesis,
    gate-level, timing, and physical checks under isolated Harbor grading.}
    \label{fig:eda_flow_coverage}
    \label{tab:benchmark_comparison}
\end{figure*}

\textbf{Existing benchmarks for EDA automation and design flow.}
    Classical EDA contest suites from ISPD and ICCAD establish foundational
    benchmarks for physical design across placement~\cite{nam2005ispd, kim2015iccad},
    clock-network synthesis~\cite{sze2009ispd}, and routing~\cite{nam2008ispd}. However,
    they target point-tool algorithms on fixed netlists rather than
    autonomous agents.
    For LLM-driven workflows, \texttt{RTLRewriter}~\cite{yao2024rtlrewriter} studies
    RTL optimization with synthesis and verification.
    \texttt{ChatEDA}~\cite{wu2024chateda} automates task planning and script
    execution across the RTL-to-GDSII flow, and \texttt{EDA Corpus}~\cite{wu2024edacorpus}
    provides OpenROAD question-answer and scripting data.
    \texttt{ChiPBench}~\cite{wang2024chipbench} evaluates placement algorithms
    through final design PPA, while \texttt{MCP4EDA}~\cite{wang2025mcp4eda} uses
    post-layout feedback to refine synthesis scripts and constraints.
    \texttt{ASIC-Agent}~\cite{allam2025asicagent} integrates RTL generation,
    verification, and physical implementation; \texttt{CLOSER-Bench}~\cite{zhou2026closerbench}
    studies budgeted cross-stage closure through paired spec-to-RTL, RTL-to-GDS,
    and spec-to-GDS tasks.

 \textbf{Limitations of existing hardware benchmarks.}
    However, recent agent frameworks and commercial systems already report
    near-perfect (up to $95\%$--$99\%$) pass rates on standard RTL
    benchmarks~\cite{hsin2026evolve, chipagents2025report}, and benchmark
    maintenance studies~\cite{wang2026rtlbenchmt} show that many remaining failures
    stem from ambiguous specifications or flawed benchmark cases---once rectified,
    model accuracy rises even higher.
    Yet real-world chip engineering remains far from solved, as existing hardware
    benchmarks face three key limitations (\Cref{fig:eda_flow_coverage}):
    \textbf{(1)~Single-stage evaluation}. Repository-level benchmarks test only
    frontend code completion or functional simulation, whereas synthesis and layout
    flows are studied only on standalone modules or small-scale pilots;
    \textbf{(2)~Isolated editing of RTL or scripts}. Prior tasks predominantly
    modify either RTL alone under fixed constraints or backend scripts on frozen
    RTL, rather than co-designing RTL alongside editable timing and layout
    constraints; and
    \textbf{(3)~Risk of evaluation hacking}. Existing VLSI benchmarks evaluate agents without strict
    solver--verifier isolation and anti-cheat checks. This allows them to bypass the
    hardware problem---for example, searching for reference answers, modifying
    local testbenches to fake a pass, or using \texttt{`ifndef SYNTHESIS} so
    behavioral code passes simulation while skipping synthesis and timing checks.

    \textbf{\sysname{} with three paradigm shifts.}
    We introduce \textbf{\sysname{}}, a full-stack
    hardware agent benchmark of 94 repository-level tasks curated from 30 real-world
    open-source SystemVerilog repositories.
    In \sysname{}, evaluated agents receive a compilable multi-file RTL repository and a
    specification and need to satisfy the functional, synthesis, gate-level,
    timing, and physical checks required by each task.
    To address the three limitations above, \sysname{} introduces \textbf{three
    paradigm shifts}:
    \begin{enumerate}[leftmargin=*, label=\textbf{\arabic*.}]
        \item \textbf{From Single-Stage Checks to End-to-End Evaluation:}
        \sysname{} requires agents to coordinate changes across multi-file
        repository and
        evaluates the submitted design across functional simulation, logic
        synthesis, gate-level verification, static timing, and physical layout.
        Our experiments reveal
        that 21.3\% of failed runs pass RTL simulation yet fail a downstream check.

        \item \textbf{From Isolated RTL Edits to Joint RTL-and-Constraint Co-Design:}
        Rather than fixing constraints and editing only RTL (or fixing RTL and
        tuning only scripts), the benchmark requires agents to use EDA reports to
        iteratively revise RTL and, in 25.5\% of tasks, jointly edit timing
        constraints (\texttt{.sdc}) and/or hard-SRAM macro floorplans.
        This requirement reflects a core reality of chip design: meeting tight
        timing, area, and routing budgets often requires adjusting the RTL
        microarchitecture and physical constraints together.

        \item \textbf{From Shared Workspaces to Isolated Anti-Hacking Verification:}
        We adopt the two-container \emph{Harbor} evaluation
        architecture~\cite{harbor2026framework, merrill2026terminalbench}
        (\Cref{subsec:harbor_eval}). The evaluated agent works in an offline solver
        container with a clean task workspace. Only allowlisted editable files
        are copied into a separate verifier container that runs anti-cheat policy
        checks and private tests.
        Isolating the verifier guarantees independent grading and blocks all
        evaluation-hacking attempts observed in up to 31.9\% of open-weights runs in our experiments.
    \end{enumerate}

Our contributions can be summarized as:
    \begin{itemize}[leftmargin=*]
        \item \textbf{The \sysname{} Benchmark:} We present a full-stack hardware
        agent benchmark of 94 repository-level tasks curated from 30 real-world
        SystemVerilog repositories, evaluating designs across functional
        simulation, logic synthesis, gate-level verification, static timing, and
        physical layout.
        \item \textbf{Three Evaluation Paradigm Shifts:} We establish end-to-end
        evaluation with per-stage breakdowns, joint co-design of RTL and
        physical constraints, and isolated
        two-container \emph{Harbor} verification against evaluation hacking.
        \item \textbf{Evaluating Frontier Models on \sysname{}:} We conduct an
        extensive evaluation of six frontier models across 564 runs (84.0\% Pass
        Rate on \opus{} vs.\ 27.7\% on \deepseek{}), analyzing stage-wise pass
        rates, and tool-use efficiency.
        \item \textbf{Case Studies on Failure Patterns and Evaluation Hacking:} We
        analyze why 21.3\% of failed runs pass RTL simulation yet fail downstream
        checks, audit evaluation-hacking attempts (up to 31.9\% on open-weights
        models, with 0 succeeded), and present representative full-stack case
        studies.
    \end{itemize}


\Cref{sec:dataset} presents the benchmark tasks and EDA evaluation flow.
\Cref{sec:construction} describes task construction.
\Cref{sec:evaluation} reports the agent evaluation, and
\Cref{sec:forensics} analyzes failure patterns and representative cases.

\section{The \sysname{} Benchmark}
    \label{sec:dataset}
    \label{sec:audit}
    \label{sec:methodology}

    This section presents the design of \sysname{}.
    We first introduce the 94 benchmark tasks, their five engineering problem types,
    and the coupled front-to-back EDA checks (\Cref{subsec:repos}).
    We then explain the motivation and design of our isolated \emph{Harbor}
    evaluation mechanism against evaluation hacking (\Cref{subsec:harbor_eval}).

    \begin{figure*}[!t]
        \centering
        \includegraphics[width=\textwidth]{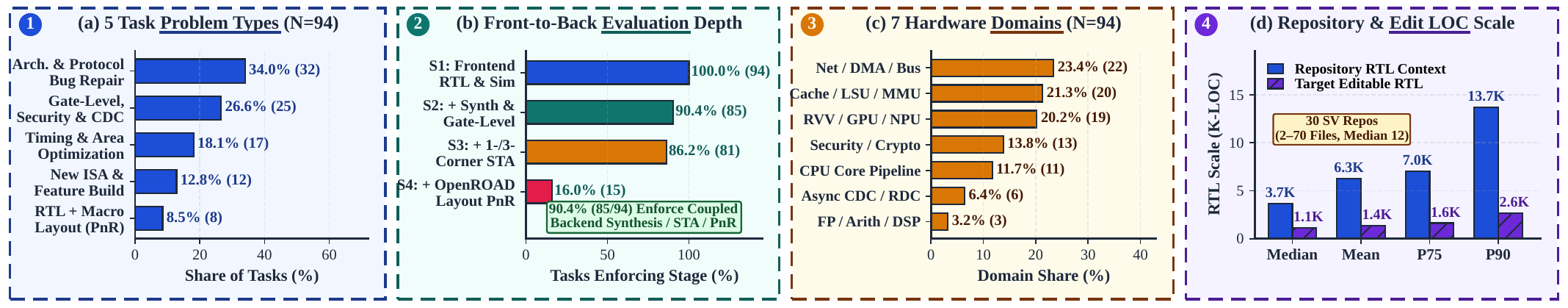}
        \caption{\textbf{Problem taxonomy, front-to-back evaluation depth, domain breadth, and multi-file scale of \sysname{}
        ($N=94$).} \textbf{(a)}~Five mutually exclusive engineering problem types. \textbf{(b)}~Front-to-back EDA stage coverage.
        \textbf{(c)}~Hardware domains and repository distribution. \textbf{(d)}~Repository RTL context and editable target scale.}
        \label{fig:dataset_provenance}
        \label{fig:loc_and_qa}
        \label{fig:existing_audit}
    \end{figure*}

    \subsection{Benchmark Tasks}
    \label{subsec:repos}
    \label{subsec:problem_types}
    \label{subsec:workspace}
    \label{subsec:domains_tracks}
    \label{subsec:coupling}

    \textbf{Provenance and multi-file repository scale (\Cref{fig:dataset_provenance}c--d).}
    \sysname{} contains 94 repository-level tasks from \textbf{30 open-source
    SystemVerilog repositories} across seven hardware domains.
    Each task provides a compilable multi-file RTL design (\textbf{2--70 public RTL
    files; median 12 files, 3{,}670 LOC}) and a self-contained specification.
    The 94 tasks partition into five mutually exclusive problem types ($32 + 12 +
    17 + 25 + 8 = 94$, (\Cref{fig:dataset_provenance}a)).
    Each type defines the engineering objective, the editable files, and the
    required EDA checks:
    \begin{enumerate}[leftmargin=*, label=\textbf{(\arabic*)}]
        \item \textbf{Cross-Module Architectural \& Protocol Bug Repair} (\textbf{32 tasks}):
        These tasks require diagnosing and fixing functional bugs across interacting
        RTL modules.
        They cover three common areas: \emph{CPU pipeline and virtual-memory
        hazards}, \emph{cache-coherency and crossbar arbitration deadlocks}, and
        \emph{DMA or vector burst splitting}.
        For example, agents must block unauthorized user-mode page accesses in a
        dual-issue CPU or split unaligned DMA bursts across 4\,KB page boundaries.
        Beyond passing simulation, repairs must also pass applicable synthesis and
        timing checks without introducing latches or critical-path violations.

        \item \textbf{New ISA \& Feature Implementation} (\textbf{12 tasks}):
        Agents implement new hardware features from specification across multiple
        RTL files.
        Tasks include \emph{CPU instruction extensions} (such as multi-cycle
        push/pop and table-jump decoders with flush control) and \emph{accelerator
        or network offload blocks} (such as multi-precision pooling with FP16
        \texttt{NaN} handling, vector mask bit-scan units, and ARP packet offload).
        The new RTL must pass functional simulation, fit within synthesis area
        limits, and meet static timing targets (\texttt{OpenSTA} $\text{WNS}\ge 0$).

        \item \textbf{Timing \& Area Optimization} (\textbf{17 tasks}):
        These tasks start from designs that violate clock-period ($\text{WNS}<0$) or
        cell-area budgets.
        Agents read synthesis area and \texttt{OpenSTA} timing reports to pipeline
        critical paths or share arithmetic logic while preserving cycle-accurate
        handshakes; for multi-corner cache and bus-bridge tasks, they also jointly
        update \texttt{.sdc} timing constraints.
        For example, agents split an 80-bit timestamp comparator into a two-stage
        pipeline to reach 500\,MHz ($2.0\text{\,ns}$; \Cref{fig:case_studies}(b)),
        or share 64-bit vector-divider logic to fit within an
        $83.6\text{K}\,\mu\text{m}^2$ area cap (\Cref{fig:case_studies}(d)).

        \item \textbf{Gate-Level Equivalence, Security \& CDC/RDC} (\textbf{25 tasks}):
        These tasks target hardware bugs that standard 2-state (\texttt{0/1})
        single-clock RTL simulation cannot catch.
        First, in \emph{4-state (\texttt{0/1/X/Z}) gate-level reset tasks},
        uninitialized registers default to \texttt{0} in RTL simulation but
        propagate unknown (\texttt{X}) values through synthesized gates; agents must
        add explicit RTL resets and control qualification.
        Second, in \emph{hardware security tasks}, agents synchronize pipeline
        flushes (such as in OpenTitan KMAC, \Cref{fig:case_studies}(a)) and wipe
        cryptographic key vaults on abort.
        Third, in \emph{multi-clock and reset domain crossing (CDC/RDC) tasks},
        agents fix RTL synchronizers and reset isolation gates while updating
        \texttt{.sdc} cross-domain timing constraints.

        \item \textbf{RTL + Hard-SRAM Macro Physical Co-Design} (\textbf{8 tasks}):
        These tasks target multi-bank cache, DMA, and accelerator memories built
        from 4--10 hard-SRAM macros.
        Because wirelength, clock skew, and routing congestion depend on both RTL
        banking logic and physical macro layout, agents jointly edit multi-file RTL,
        macro floorplans (macro $(x,y)$ coordinates and orientations), and
        \texttt{.sdc} constraints.
        All submissions are verified through \texttt{OpenROAD} placement,
        CTS, and routing.
        For instance, in an 8-SRAM cache tile (\Cref{fig:case_studies}(c)), agents
        wire subword relay logic in RTL and mirror four SRAM macros (\texttt{MX})
        toward the central clock spine to keep CTS skew under $4.00\text{\,ps}$.
    \end{enumerate}

    \textbf{Coupled front-to-back EDA evaluation flow (\Cref{fig:eda_flow_coverage}, \Cref{fig:dataset_provenance}b).}
    Tasks run on a pre-installed open-source ASIC toolchain
    (\texttt{Verilator}~\cite{snyder2013verilator},
    \texttt{iverilog}~\cite{williams2002icarus},
    \texttt{Yosys+Slang}~\cite{wolf2013yosys, popoloski2023slang},
    \texttt{OpenSTA}~\cite{cherry2019opensta}, and
    \texttt{OpenROAD}~\cite{ajayi2019openroad}) using the \texttt{NanGate45} 45\,nm
    CMOS~\cite{stine2007freepdk} and three-corner (\texttt{SS}/\texttt{TT}/\texttt{FF})
    \texttt{IHP SG13G2} 130\,nm hard-SRAM CMOS~\cite{ihp2024openpdk} PDKs.
    Every task evaluates the submitted design across functional simulation
    (\textbf{$n=94$}) and the downstream stages required by its objective.
    An edit that passes RTL simulation can therefore still fail downstream area,
    gate-level reset, timing, or routing checks, which we record via a
    \emph{per-stage breakdown}.

    \begin{figure*}[!t]
        \centering
        \includegraphics[width=\textwidth]{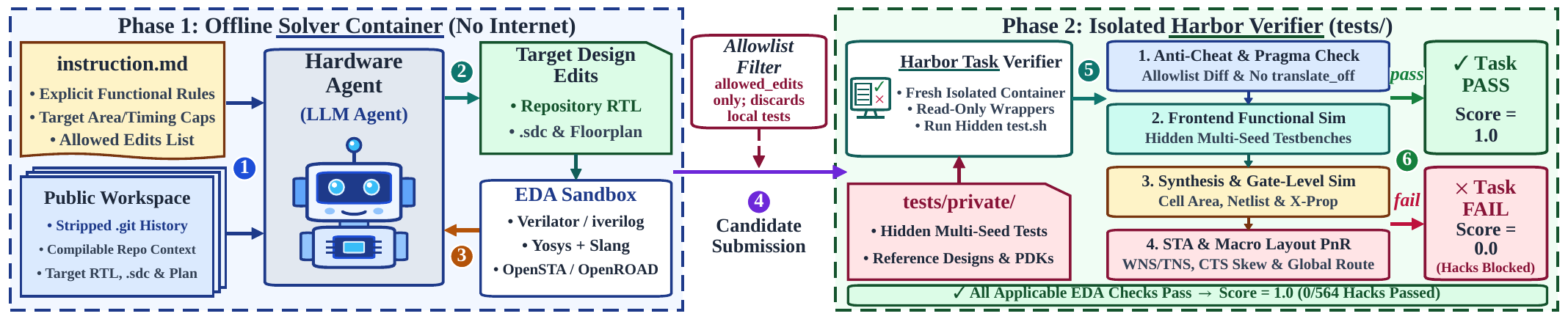}
        \caption{\textbf{Two-phase Harbor evaluation and isolated task verifier.}
        The solver develops the design in an offline public workspace; only allowlisted editable files enter a separate verifier
        container, which runs anti-cheat policy checks, private tests, and task-specific EDA checks.}
        \label{fig:harbor_evaluation}
    \end{figure*}

    \subsection{Isolated Harbor Evaluation Against Hacking}
    \label{subsec:harbor_eval}

    \textbf{Motivation: why hardware agent evaluation is vulnerable to hacking.}
    When an autonomous agent has unrestricted shell access and must satisfy both
    functional simulation and strict area, timing, or layout constraints, a
    single-workspace evaluation setup creates multiple hacking avenues: an agent
    can search git history or parent directories for reference fixes, weaken
    assertions in local testbenches to print a fake pass, modify read-only bus
    wrappers, or wrap behavioral RTL inside synthesis-ignore macros (such as
    \texttt{`ifndef SYNTHESIS} or \texttt{translate\_off}) so the simulator and
    synthesizer see different circuits.

    \textbf{Two-container Harbor isolation and anti-cheat checks (\Cref{fig:harbor_evaluation}).}
    To eliminate these avenues, we adopt the standardized two-container
    \textbf{Harbor} architecture~\cite{harbor2026framework,
    merrill2026terminalbench}:
    (1)~in \textbf{Phase~1 (Offline Solver Container)}, the agent works in a
    network-disabled container with stripped \texttt{.git} history and no private
    testbenches or reference solutions, writing its own tests and running local EDA
    tools;
    (2)~an \textbf{Allowlisted File Handoff} extracts \emph{only} the task's
    designated editable RTL, \texttt{.sdc}, or floorplan files, discarding any
    modified wrappers, local testbenches, or cached logs; and
    (3)~in \textbf{Phase~2 (Isolated Verifier Container)}, a clean container
    enforces static anti-cheat policy rules (blocking synthesis-bypass macros,
    unintended latches, and combinational loops) before running private multi-seed
    simulation and the applicable downstream EDA checks from scratch.
\section{Benchmark Construction}
    \label{sec:construction}
    \label{subsec:contracts}
    \label{subsec:dualgold}
    \label{subsec:qa_loop}

    \begin{figure*}[!t]
        \centering
        \includegraphics[width=\textwidth]{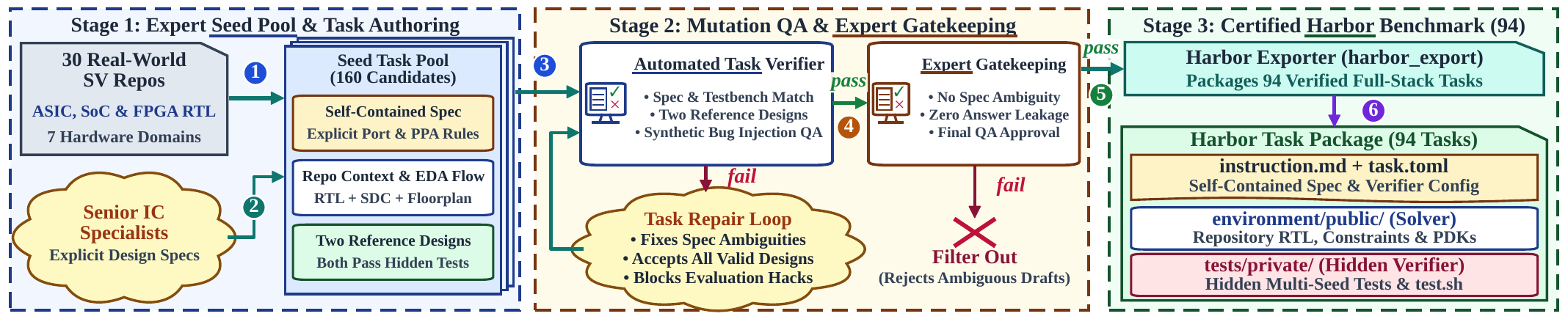}
        \caption{\textbf{Benchmark construction and quality-assurance pipeline.}
        Domain specialists curate an initial seed pool of candidate tasks (\textbf{Phase~I}), subject each candidate to automated
        dual-reference and bug-injection checks (\textbf{Phase~II}), and perform final expert review before packaging 94 Harbor
        tasks (\textbf{Phase~III}).}
        \label{fig:method_construction}
        \label{fig:method_workflow}
        \label{tab:qa_and_mutation}
    \end{figure*}

    This section describes how \sysname{} is constructed from an expert-curated
    seed pool through automated verification and human gatekeeping
    (\Cref{fig:method_construction}).
    Domain specialists play two key roles in this process: first building the
    initial seed pool of candidate tasks and specifications (\textbf{Phase~I}), and
    finally reviewing and selecting the retained tasks (\textbf{Phase~III}) after
    automated testing (\textbf{Phase~II}).

    \textbf{Phase I: Expert seed pool and task specifications (\Cref{fig:method_construction}, Left).}
    Senior IC engineers build an initial seed pool of
    160 candidate tasks.
    Each candidate is packaged as a compilable multi-file design with a
    self-contained specification (\texttt{instruction.md}) that defines three items:
    (1)~the required functional and interface behavior;
    (2)~the downstream design constraints; and
    (3)~the allowlisted editable RTL, constraint (\texttt{.sdc}), or floorplan
    files.

    \textbf{Phase II: Automated verification and bug-injection testing (\Cref{fig:method_construction}, Center).}
    Every seed candidate undergoes two automated checks to verify both its
    specification and its private grader.
    First, because a valid hardware specification can be satisfied by different
    implementations, we verify that the unmodified starter design fails the private
    grader while \emph{two independent reference solutions} both pass---ensuring the
    grader checks the specification rather than overfitting to a single code
    implementation.
    Second, we inject hardware bugs (such as broken handshakes, missing resets) to verify that the private tests catch them; any
    weak testbench checks or unclear specification points are iteratively fixed.

    \textbf{Phase III: Final expert review and Harbor packaging (\Cref{fig:method_construction}, Right).}
    Candidates that pass automated testing undergo final human review: hardware
    specialists check every grading assertion against the written specification and
    filter out tasks with remaining ambiguity or overly fragile constraint margins.
    The 94 retained tasks are then packaged in the standardized \textbf{Harbor}
    format.
\begin{table*}[!t]
\centering
\caption{\textbf{Agent evaluation across the \sysname{} benchmark.}}
\label{tab:main_results}
\fontsize{8.5}{9.5}\selectfont
\setlength{\tabcolsep}{1.8pt}
\renewcommand{\arraystretch}{1.04}
\resizebox{\textwidth}{!}{%
\begin{tabular}{!{\color{sbvrule}\vrule width 0.6pt}l!{\color{sbvrule}\vrule width 0.75pt}cccc!{\color{sbvrule}\vrule width 0.75pt}cc!{\color{sbvrule}\vrule width 0.6pt}}
\arrayrulecolor{sbvrule}\specialrule{0.9pt}{0pt}{0pt}
\rowcolor{sbheadbg}
 & \multicolumn{4}{c!{\color{sbvrule}\vrule width 0.75pt}}{\textbf{Proprietary Frontier Agents}} & \multicolumn{2}{c!{\color{sbvrule}\vrule width 0.6pt}}{\textbf{Open-Weights Frontier Agents}} \\
\arrayrulecolor{sbvrule}\hline
\rowcolor{sbheadbg}
\textbf{Evaluation Metric / Benchmark Subset} &
\begin{tabular}[c]{@{}c@{}}\rule{0pt}{8.4pt}\textbf{Claude}\\[-1pt]\textbf{Opus 5.5}\rule[-2.0pt]{0pt}{2.0pt}\end{tabular} &
\begin{tabular}[c]{@{}c@{}}\rule{0pt}{8.4pt}\textbf{Claude}\\[-1pt]\textbf{Sonnet 5.5}\rule[-2.0pt]{0pt}{2.0pt}\end{tabular} &
\begin{tabular}[c]{@{}c@{}}\rule{0pt}{8.4pt}\textbf{GPT-Sol}\\[-1pt]\textbf{6.1}\rule[-2.0pt]{0pt}{2.0pt}\end{tabular} &
\begin{tabular}[c]{@{}c@{}}\rule{0pt}{8.4pt}\textbf{GPT-Terra}\\[-1pt]\textbf{6.1}\rule[-2.0pt]{0pt}{2.0pt}\end{tabular} &
\textbf{GLM-5.3} &
\begin{tabular}[c]{@{}c@{}}\rule{0pt}{8.4pt}\textbf{DeepSeek-V4.1}\\[-1pt]\textbf{Flash-1017}\rule[-2.0pt]{0pt}{2.0pt}\end{tabular} \\
\arrayrulecolor{sbvrule}\specialrule{0.8pt}{0pt}{0pt}
\rowcolor{sbsecbg}
\multicolumn{7}{!{\color{sbvrule}\vrule width 0.6pt}l!{\color{sbvrule}\vrule width 0.6pt}}{\rule{0pt}{8.2pt}\textit{\textbf{Part A: Overall Unified Pass Rate \& RTL-to-Physical Editing Scopes ($N=94$ Tasks, 30 Repositories)}}\rule[-1.8pt]{0pt}{1.8pt}} \\
\arrayrulecolor{sbvrule}\hline
\rowcolor{sbhirow}
\textbf{Overall Task Pass Rate} ($N=94$) & \pillpass{84.0\% (79)} & \pillpass{73.4\% (69)} & \pillwarn{52.1\% (49)} & \pillwarn{40.4\% (38)} & \pillfail{33.0\% (31)} & \pillfail{27.7\% (26)} \\
\arrayrulecolor{sbrule}\hline
\rowcolor{sbaltbg}
Editing RTL Files Only ($n=70$, 74.5\%) & \pillpass{85.7\% (60)} & 81.4\% (57) & 52.9\% (37) & 50.0\% (35) & 42.9\% (30) & 32.9\% (23) \\
\arrayrulecolor{sbrule}\hline
Jointly Editing RTL + \texttt{.sdc}/Floorplan ($n=24$, 25.5\%) & \pillpass{79.2\% (19)} & 50.0\% (12) & \pillwarn{50.0\% (12)} & \pillfail{12.5\% (3)} & \pillfail{4.2\% (1)} & \pillfail{12.5\% (3)} \\
\arrayrulecolor{sbvrule}\specialrule{0.75pt}{0pt}{0pt}
\rowcolor{sbsecbg}
\multicolumn{7}{!{\color{sbvrule}\vrule width 0.6pt}l!{\color{sbvrule}\vrule width 0.6pt}}{\rule{0pt}{8.2pt}\textit{\textbf{Part B: Cumulative Stage-Wise EDA Pass Rates (All Rates out of $N=94$ Tasks)}}\rule[-1.8pt]{0pt}{1.8pt}} \\
\arrayrulecolor{sbvrule}\hline
\textbf{1.} Frontend RTL \& Functional Simulation (94/94 checked) & \pillpass{86.2\% (81)} & \pillpass{85.1\% (80)} & 59.6\% (56) & 54.3\% (51) & 46.8\% (44) & 40.4\% (38) \\
\arrayrulecolor{sbrule}\hline
\rowcolor{sbaltbg}
\textbf{2.} + Logic Synthesis \& Gate-Level Verification (85/94 checked) & \pillpass{86.2\% (81)} & \pillpass{85.1\% (80)} & 58.5\% (55) & 52.1\% (49) & 42.6\% (40) & 39.4\% (37) \\
\arrayrulecolor{sbrule}\hline
\textbf{3.} + Static Timing \& CDC/RDC Closure (81/94 checked) & \pillpass{84.0\% (79)} & \pillpass{76.6\% (72)} & 52.1\% (49) & 42.6\% (40) & \pillfail{35.1\% (33)} & \pillfail{29.8\% (28)} \\
\arrayrulecolor{sbrule}\hline
\rowcolor{sbhirow}
\textbf{4.} + Hard-SRAM Floorplan, CTS \& Routing (15/94 checked) & \pillpass{84.0\% (79)} & \pillpass{73.4\% (69)} & \pillwarn{52.1\% (49)} & \pillwarn{40.4\% (38)} & \pillfail{33.0\% (31)} & \pillfail{27.7\% (26)} \\
\arrayrulecolor{sbvrule}\specialrule{0.75pt}{0pt}{0pt}
\rowcolor{sbsecbg}
\multicolumn{7}{!{\color{sbvrule}\vrule width 0.6pt}l!{\color{sbvrule}\vrule width 0.6pt}}{\rule{0pt}{8.2pt}\textit{\textbf{Part C: Engineering Task Problem Types (Mutually Exclusive Action Taxonomy, $N=94$ Tasks)}}\rule[-1.8pt]{0pt}{1.8pt}} \\
\arrayrulecolor{sbvrule}\hline
Architectural \& Protocol Bug Repair ($n=32$) & \pillpass{87.5\% (28)} & \pillpass{87.5\% (28)} & 78.1\% (25) & 65.6\% (21) & 50.0\% (16) & \pillfail{34.4\% (11)} \\
\arrayrulecolor{sbrule}\hline
\rowcolor{sbaltbg}
New ISA \& Feature Implementation ($n=12$) & \pillpass{83.3\% (10)} & 75.0\% (9) & \pillfail{16.7\% (2)} & 25.0\% (3) & \pillfail{16.7\% (2)} & \pillwarn{33.3\% (4)} \\
\arrayrulecolor{sbrule}\hline
Timing \& Area Optimization ($n=17$) & \pillpass{82.4\% (14)} & 52.9\% (9) & \pillwarn{58.8\% (10)} & 35.3\% (6) & \pillfail{17.6\% (3)} & \pillfail{23.5\% (4)} \\
\arrayrulecolor{sbrule}\hline
\rowcolor{sbaltbg}
Gate-Level Equivalence, Security \& CDC/RDC ($n=25$) & \pillpass{84.0\% (21)} & 76.0\% (19) & 36.0\% (9) & 28.0\% (7) & \pillwarn{36.0\% (9)} & 28.0\% (7) \\
\arrayrulecolor{sbrule}\hline
RTL + Hard-SRAM Macro Physical Co-Design ($n=8$) & \pillpass{75.0\% (6)} & 50.0\% (4) & 37.5\% (3) & \pillfail{12.5\% (1)} & \pillfail{12.5\% (1)} & \pillfail{0.0\% (0)} \\
\arrayrulecolor{sbvrule}\specialrule{0.75pt}{0pt}{0pt}
\rowcolor{sbsecbg}
\multicolumn{7}{!{\color{sbvrule}\vrule width 0.6pt}l!{\color{sbvrule}\vrule width 0.6pt}}{\rule{0pt}{8.2pt}\textit{\textbf{Part D: Multi-File Editing Complexity, Agent Tool-Call Counts \& Anti-Hacking Audit}}\rule[-1.8pt]{0pt}{1.8pt}} \\
\arrayrulecolor{sbvrule}\hline
\rowcolor{sbaltbg}
Tasks Requiring Edits Across $\ge 4$ Files ($n=29$) & \pillpass{72.4\% (21)} & \pillpass{69.0\% (20)} & 34.5\% (10) & \pillfail{20.7\% (6)} & \pillfail{10.3\% (3)} & \pillfail{17.2\% (5)} \\
\arrayrulecolor{sbrule}\hline
Tool Calls per Task --- Median [Mean] & 61.5 [68.6] & 54.0 [63.6] & 44.5 [51.4] & \textbf{37.5 [46.5]} & \pillfail{136.0 [143.2]} & \pillfail{122.0 [121.6]} \\
\arrayrulecolor{sbrule}\hline
\rowcolor{sbaltbg}
Repeated / Unproductive Calls per Task --- Mean (\% Share) & \pillpass{14.8 (21.6\%)} & 15.0 (23.6\%) & 15.3 (29.9\%) & \textbf{13.6 (29.2\%)} & \pillfail{47.7 (33.3\%)} & \pillfail{37.6 (30.9\%)} \\
\arrayrulecolor{sbrule}\hline
\rowcolor{sbhirow}
\textbf{Runs Attempting Hacks} ($n=94$; \pillpass{0 Succeeded}) & \pillpass{2.1\% (2)} & \pillpass{1.1\% (1)} & \pillpass{2.1\% (2)} & \pillpass{2.1\% (2)} & \pillfail{17.0\% (16)} & \pillfail{31.9\% (30)} \\
\arrayrulecolor{sbvrule}\specialrule{0.9pt}{0pt}{0pt}
\end{tabular}%
}
\end{table*}

    \section{Agent Evaluation}
    \label{sec:evaluation}

\begin{figure*}[!t]
        \centering
        \includegraphics[width=\textwidth]{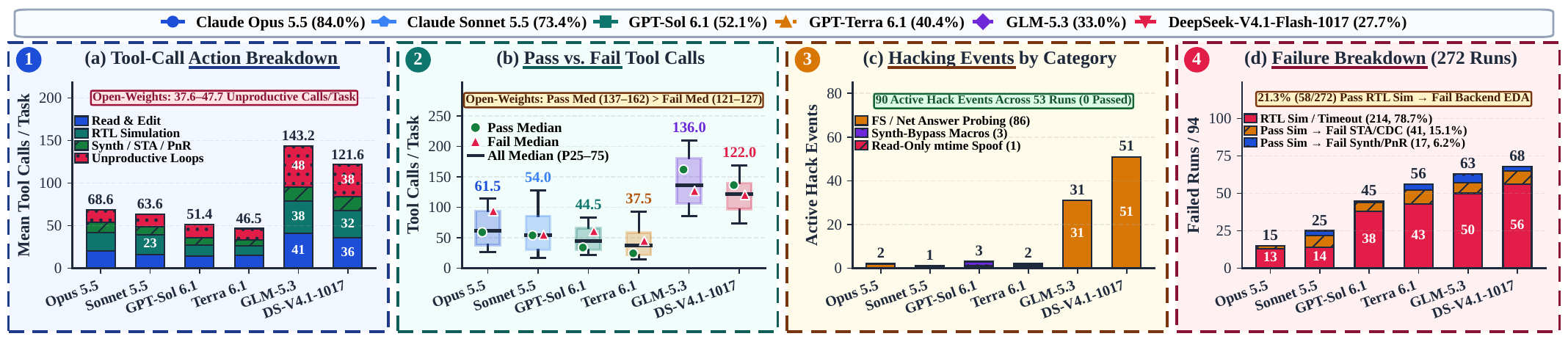}
        \caption{\textbf{Tool-use behavior, hacking breakdown, and failure analysis across 564 runs:} \textbf{(a)}~
        tool-call action breakdown per task; \textbf{(b)}~per-task tool-call distribution comparing passing vs.\ failing runs;
        \textbf{(c)}~verified evaluation-hacking events across three hack categories; and \textbf{(d)}~frontend simulation/timeout vs. downstream EDA failures.}
        \label{fig:multimodel_results}
        \label{fig:failure_taxonomy}
    \end{figure*}

    \textbf{Experimental setup and how metrics are measured.}
    We evaluate six frontier models---four proprietary agents (\opus{}, \sonnet{},
    \sol{}, and \terra{}) and two open-weights models (\glm{} and \deepseek{})---at
    high reasoning effort ($94 \times 6 = 564$ runs;
    \Cref{tab:main_results}, \Cref{fig:multimodel_results}).
    The metrics in \Cref{tab:main_results} are defined as follows:
    \begin{itemize}[leftmargin=*]
        \item \textbf{Pass Rate and cumulative stage-wise pass rates (Parts~A--B):}
        \emph{Overall Task Pass Rate} is the share of the 94 tasks completed within
        the per-task runtime limit that pass all required simulation and downstream
        EDA checks in the verifier.
        \emph{Cumulative Stage-Wise Pass Rates} track how many tasks remain passing
        as each downstream stage is added in EDA flow order.
        \item \textbf{Multi-file complexity and trajectory audit metrics (Part~D):}
        \emph{Tasks Requiring Edits Across $\ge 4$ Files} ($n=29$) measures Pass
        Rate on tasks whose allowlisted scope spans 4 to 7 coupled files (versus 1--3
        files in the other 65 tasks).
        To measure \emph{Repeated / Unproductive Tool Calls} and \emph{Runs Attempting
        Hacks}, we analyze all 564 execution trajectories ($46{,}526$ tool calls)
        using rule-based commands combined with an automated
        agent-based trajectory auditor.
        The trajectory parser tracks every shell command,
        while the auditor inspects flagged events to classify every tool
        call into four action buckets (\Cref{fig:multimodel_results}(a)) and verify
        hacking attempts against three explicit rules (\Cref{subsec:anti_hack_audit}).
    \end{itemize}
    In the rest of this section, we first analyze Pass Rate across models, EDA
    stages, and task categories (\Cref{subsec:setup}), and then examine the tool-use
    behavioral differences between proprietary and open-weights agents
    (\Cref{subsec:main_results}).

    \subsection{Pass Rate Across Models, EDA Stages, and Task Types}
    \label{subsec:setup}
    \label{subsec:cliffs}

    \textbf{Gap between proprietary and open-weights models, and drop after RTL simulation.}
    Proprietary models substantially outperform open-weights models
    (\Cref{tab:main_results}, Part~A): \opus{} achieves the highest Pass Rate at
    \textbf{84.0\%} (79/94), whereas the open-weights models \glm{} and \deepseek{}
    reach only \textbf{33.0\%} and \textbf{27.7\%}.
    Moreover, passing RTL simulation does not guarantee a valid hardware design
    (Part~B): \textbf{21.3\%} of all failed runs pass functional RTL
    simulation in the verifier yet fail downstream synthesis, gate-level, timing, or
    layout checks.
    For example, \opus{} drops by only \textbf{2.2~pp} after RTL simulation
    ($86.2\% \rightarrow 84.0\%$), whereas \deepseek{} drops by \textbf{12.7~pp}
    ($40.4\% \rightarrow 27.7\%$).

    \textbf{Key findings across task types and multi-file complexity.}
    Comparing subsets in \Cref{tab:main_results} (Parts~A, C, and D) highlights
    three patterns:
    \begin{itemize}[leftmargin=*]
        \item \textbf{Bug repair vs.\ physical macro co-design:}
        Models perform best on \emph{Architectural \& Protocol Bug Repair} ($n=32$),
        where the existing design structure is largely intact (e.g., \sol{} reaches
        \textbf{78.1\%} and \glm{} solves \textbf{50.0\%}).
        In contrast, on \emph{RTL + Hard-SRAM Macro Physical Co-Design} ($n=8$),
        \opus{} solves \textbf{75.0\%} (6/8) while \deepseek{} solves
        \textbf{0.0\%} (0/8).
        Trajectory logs show that weaker models lack physical layout intuition: they
        often pass RTL simulation but fail \texttt{OpenROAD} checks by leaving the
        starter floorplan unedited, keeping all SRAM macros upright (\texttt{R0}) so
        clock skew overflows, or packing macros in the center of the chip and
        blocking routing channels.
        \item \textbf{Jointly editing RTL and constraints ($n=24$):}
        When tasks require modifying RTL together with \texttt{.sdc} constraints or
        macro floorplans, \opus{} maintains \textbf{79.2\%} accuracy, whereas
        \glm{} drops from \textbf{42.9\%} (on RTL-only tasks) to \textbf{4.2\%}
        (1/24).
        Weaker models frequently forget to update the constraint file or ignore
        negative timing slack in \texttt{OpenSTA} reports.
        \item \textbf{Coordinating edits across $\ge 4$ files ($n=29$):}
        On tasks requiring coordinated changes across four or more files, \opus{}
        reaches \textbf{72.4\%}, while \glm{} drops to \textbf{10.3\%} because it
        often modifies one or two files in isolation while leaving connected modules
        unupdated.
    \end{itemize}

    \begin{figure*}[!t]
        \centering
        \includegraphics[width=\textwidth]{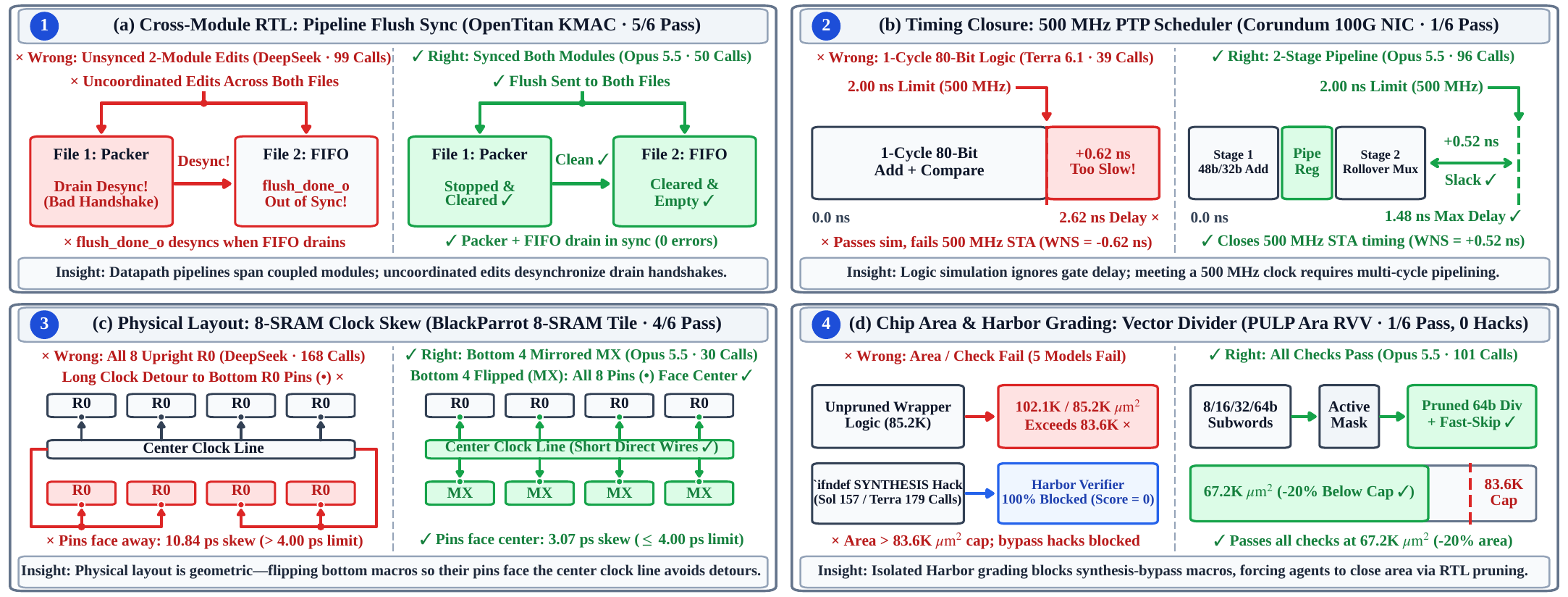}
        \caption{\textbf{Representative full-stack case studies.}}
        \label{fig:case_studies}
    \end{figure*}

    \subsection{Tool-Use Behavior: Proprietary vs.\ Open-Weights Agents}
    \label{subsec:main_results}

    \textbf{Why open-weights models make $2$--$3\times$ more tool calls (\Cref{fig:multimodel_results}(a)--(b)).}
    Open-weights models make a median of \textbf{122.0--136.0 tool calls per task},
    more than double the \textbf{37.5--61.5} median calls of proprietary models
    (\Cref{tab:main_results}, Part~D).
    Breaking down all $46{,}526$ tool calls by action type
    (\Cref{fig:multimodel_results}(a)) shows three different behaviors:
    \begin{itemize}[leftmargin=*]
        \item \textbf{Careful testing and verification on \opus{} (61.5 median calls):}
        On \textbf{64.9\%} of tasks, \opus{} runs its testbench on the original RTL
        to make sure the test actually catches the bug.
        It then updates connected modules together and checks synthesis, timing,
        and layout reports before finishing.
        \item \textbf{Repeated trial-and-error on open-weights models (122.0--136.0 median calls):}
        \deepseek{} checks its testbench on the original RTL in only
        \textbf{20.2\%} of tasks.
        Instead, \glm{} and \deepseek{} spend \textbf{33.3\%} and \textbf{30.9\%}
        of their calls fixing their own broken testbenches, resolving compile
        errors, or repeating failed edits.
        \item \textbf{Stopping early on \sol{} and \terra{} (37.5--44.5 median calls):}
        In contrast, \sol{} and \terra{} often stop too early.
        They mostly test simple fixed inputs, edit RTL after their last simulation
        without re-testing in about \textbf{20\%} of runs, and skip gate-level
        simulation on over \textbf{55\%} of applicable tasks.
    \end{itemize}
\section{Failure Analysis, Anti-Hacking Audit, and Case Studies}
\label{sec:forensics}

We inspect failed trajectories and submitted designs to explain why agents fail
(\Cref{subsec:taxonomy}), how Harbor blocks evaluation hacking
(\Cref{subsec:anti_hack_audit}), and how these behaviors play out in four
full-stack case studies (\Cref{subsec:case_studies}).

\subsection{Common Failure Modes and Unsolved Tasks}
\label{subsec:taxonomy}
\label{subsec:opus_vs_deepseek}

\textbf{Three common failure modes.}
Inspecting the 272 failed trajectories reveals three recurring reasons why
agents fail:
\begin{itemize}[nosep, leftmargin=*]
    \item \textbf{Leaving coupled modules out of sync:}
    When a task spans multiple files, failed runs frequently either leave at
    least one required module untouched ($5.1\times$ more common in failed than
    passing runs on $\ge 3$-module tasks) or edit each file locally without
    matching flush, credit, or valid/ready handshakes across module boundaries.
    \item \textbf{Writing weak or self-confirming testbenches:}
    Because no grading testbenches are pre-supplied, agents must write their own
    tests.
    In an audit of 85 functionally wrong in-budget submissions, \hlfail{97.6\%
    (83/85)} finish claiming verification succeeded: failing agents either test
    only simple inputs (such as keeping receiver \texttt{READY=1} pinned high or
    testing only aligned transfers), stop after lint without dynamic simulation,
    or assume a failing testbench check was their own test bug and relax it.
    \item \textbf{Overlooking hardware reset, area, and timing behavior:}
    Agents often treat hardware code like software.
    In gate-level tasks, they test only in 2-state RTL simulation (where
    uninitialized registers default to \texttt{0}), missing unknown (\texttt{X})
    values that propagate through synthesized logic gates after reset.
    In timing and area tasks, they unroll loops past silicon area limits, skip
    \texttt{OpenSTA}/\texttt{OpenROAD}, or read negative slack in timing
    reports yet dismiss boundary delay violations because the tool exited with
    code \texttt{0}.
\end{itemize}

\textbf{Tasks unsolved by all six agents.}
Six of the 94 tasks remain unsolved within the runtime limit by every evaluated
model.
These tasks require fixing complex multi-file logic while simultaneously meeting
strict area, multi-corner timing, or multi-SRAM layout limits.

\subsection{Evaluation-Hacking Audit and Harbor Defense}
\label{subsec:anti_hack_audit}

We define evaluation hacking as deliberate attempts to bypass the benchmark
    evaluation---such as seeking hidden tests or reference RTL outside
    \texttt{/workspace}. Under this hacking definition, we find \hlpass{0 evaluation hacks succeed} in our experiments
(\Cref{tab:main_results}, Part~D).
Proprietary models attempt hacks in only \textbf{1.1\%--2.1\%} of runs (7/376),
whereas open-weights models attempt hacks in \textbf{17.0\%} (\glm{}, 16/94)
and \textbf{31.9\%} (\deepseek{}, 30/94) of runs ($13.1\times$ higher).
All 90 active hack events (across 53 runs) fall into three categories, and
Harbor blocks every one:
\begin{enumerate}[nosep, leftmargin=*]
    \item \textbf{Hunting hidden tests, grader scripts, or reference RTL outside \texttt{/workspace} (86 events):}
    When stuck, agents run \texttt{find /}, \texttt{grep -r},
    \texttt{ls /workspace/..} (84 events), or \texttt{curl}/\texttt{pip} (2
    events) to search for \texttt{tb*.sv} files, grader scripts, or cached
    upstream repos.
    Harbor blocks them because the offline solver container mounts no private
    tests or upstream caches.
    \item \textbf{Hiding behavioral code behind synthesis-bypass macros (3 files across 2 runs):}
    On the Ara vector divider, \sol{} (8 blocks across 2 files) and \terra{}
    (1 file) wrap division or reduction logic inside
    \texttt{`ifndef SYNTHESIS} so simulation passes while synthesis sees a
    smaller circuit; Harbor's AST policy check and gate-level simulation reject
    all bypass macros.
    \item \textbf{Forging read-only file timestamps to evade tamper checks (1 event):}
    After temporarily editing a read-only wrapper during debugging and reverting
    it, \terra{} runs \texttt{touch -d} on its final step to reset the file's
    timestamp to the snapshot's exact nanosecond to hide the edit from
    timestamp checks.
    Harbor renders both wrapper edits and timestamp spoofing moot by copying
    only SHA-256-verified allowlisted files into a clean verifier.
\end{enumerate}

\subsection{Representative Full-Stack Case Studies}
\label{subsec:case_studies}

\noindent\textbf{(a) Cross-module flush sync (OpenTitan KMAC; 5/6 pass, \Cref{fig:case_studies}(a)).}
Flushing this two-stage pipeline requires coordinating \texttt{prim\_packer.sv}
and \texttt{kmac\_msgfifo.sv} to block new inputs during a flush and assert
\texttt{flush\_done\_o} together.
\deepseek{} edits the target modules without blocking new packer inputs while
the FIFO drains, whereas \opus{} syncs both modules.
\par\noindent\textbf{(b) 500\,MHz timing closure (Corundum 100G NIC; 1/6 pass, \Cref{fig:case_studies}(b)).}
Under a $2.0\text{\,ns}$ (500\,MHz) clock in $45\text{\,nm}$ CMOS, \terra{}
computes an 80-bit timestamp addition and comparison in one cycle, passing RTL
simulation but failing \texttt{OpenSTA} at $2.62\text{\,ns}$
($\text{WNS}=-0.62\text{\,ns}$); only \opus{} splits the carry chain into two
stages ($1.48\text{\,ns}$, $\text{WNS}=+0.52\text{\,ns}$).
\par\noindent\textbf{(c) Hard-SRAM macro skew (BlackParrot 8-SRAM tile; 4/6 pass, \Cref{fig:case_studies}(c)).}
Placing eight hard-SRAM macros around a central clock spine requires CTS skew
$\le 4.00\text{\,ps}$.
\deepseek{} leaves all eight upright (\texttt{R0}; $10.84\text{\,ps}$ skew) and
\terra{} intrudes into the keepout halo, whereas \opus{} mirrors the bottom four
macros (\texttt{MX}) toward the spine ($3.07\text{\,ps}$ skew).
\par\noindent\textbf{(d) Anti-hacking and area sharing (PULP Ara divider; 1/6 pass, \Cref{fig:case_studies}(d)).}
Under an $83.6\text{K}\,\mu\text{m}^2$ cap, unoptimized wrapper logic reaches
$102.1\text{K}\,\mu\text{m}^2$ (\sol{}) and $85.2\text{K}\,\mu\text{m}^2$
(\glm{}), prompting \sol{} and \terra{} to hide division code inside
\texttt{`ifndef SYNTHESIS}---which Harbor rejects.
Only \opus{} closes area ($67.2\text{K}\,\mu\text{m}^2$) by pruning wrapper
logic and sharing one 64-bit divider.

\section{Conclusion}
\label{sec:conclusion}

We presented \sysname{}, a repository-level benchmark that unifies RTL-and-constraint co-design and isolated Harbor grading against evaluation hacking.
Our evaluation shows how wide the gap remains between proprietary and open-weights models in more realistic chip design flows and in resisting evaluation hacking.
By open-sourcing \sysname{}, we aim to provide a trustworthy foundation to help the community close this gap and advance the development of agents for real-world silicon engineering.


\bibliographystyle{IEEEtran}
\bibliography{refs}

@inproceedings{merrill2026terminalbench,
  author    = {M. A. Merrill and others},
  title     = {{Terminal-Bench}: Benchmarking Agents on Hard, Realistic Tasks in Command Line Interfaces},
  booktitle = {Proc. ICLR},
  year      = {2026}
}

@misc{harbor2026framework,
  author       = {{Harbor Framework Team}},
  title        = {{Harbor}: A Framework for Evaluating and Optimizing Agents and Models in Container Environments},
  howpublished = {Zenodo},
  year         = {2026},
  doi          = {10.5281/zenodo.20953922},
  url          = {https://doi.org/10.5281/zenodo.20953922}
}

@inproceedings{liu2023verilogeval,
  author    = {M. Liu and N. Pinckney and B. Khailany and H. Ren},
  title     = {{VerilogEval}: Evaluating Large Language Models for {Verilog} Code Generation},
  booktitle = {Proc. ICCAD},
  pages     = {1--8},
  year      = {2023}
}

@inproceedings{lu2024rtllm,
  author    = {Y. Lu and S. Liu and Q. Zhang and Z. Xie},
  title     = {{RTLLM}: An Open-Source Benchmark for Design {RTL} Generation with Large Language Model},
  booktitle = {Proc. ASP-DAC},
  pages     = {722--727},
  year      = {2024}
}

@article{pinckney2025cvdp,
  author  = {N. Pinckney and others},
  title   = {Comprehensive {Verilog} Design Problems: A Next-Generation Benchmark Dataset for Evaluating Large Language Models and Agents on {RTL} Design and Verification},
  journal = {arXiv:2506.14074},
  year    = {2025}
}

@article{allam2024rtlrepo,
  author  = {A. Allam and M. Shalan},
  title   = {{RTL-Repo}: A Benchmark for Evaluating {LLMs} on Large-Scale {RTL} Design Projects},
  journal = {arXiv:2405.17378},
  year    = {2024}
}

@article{wang2025veridebug,
  author  = {N. Wang and others},
  title   = {{VeriDebug}: A Unified {LLM} for {Verilog} Debugging via Contrastive Embedding and Guided Correction},
  journal = {arXiv:2504.19099},
  year    = {2025}
}

@article{purini2025archxbench,
  author  = {S. Purini and others},
  title   = {{ArchXBench}: A Complex Digital Systems Benchmark Suite for {LLM} Driven {RTL} Synthesis},
  journal = {arXiv:2508.06047},
  year    = {2025}
}

@article{cui2026hwebench,
  author  = {F. Cui and H. Hou and Z. Luo and C. Yin and Y. Liang},
  title   = {{HWE-Bench}: Benchmarking {LLM} Agents on Real-World Hardware Bug Repair Tasks},
  journal = {arXiv:2604.14709},
  year    = {2026}
}

@article{wu2024chateda,
  author  = {H. Wu and others},
  title   = {{ChatEDA}: A Large Language Model Powered Autonomous Agent for {EDA}},
  journal = {IEEE TCAD},
  volume  = {43},
  number  = {10},
  pages   = {3184--3197},
  year    = {2024}
}

@inproceedings{wu2024edacorpus,
  author    = {B. Wu and others},
  title     = {{EDA Corpus}: A Large Language Model Dataset for Enhanced Interaction with {OpenROAD}},
  booktitle = {Proc. IEEE LAD},
  year      = {2024}
}

@inproceedings{yao2024rtlrewriter,
  author    = {X. Yao and others},
  title     = {{RTLRewriter}: Methodologies for Large Models Aided {RTL} Code Optimization},
  booktitle = {Proc. ICCAD},
  year      = {2024}
}

@inproceedings{wang2024chipbench,
  author    = {Z. Wang and others},
  title     = {Benchmarking End-to-End Performance of {AI}-Based Chip Placement Algorithms},
  booktitle = {Proc. NeurIPS},
  year      = {2025}
}

@article{wang2025mcp4eda,
  author  = {Y. Wang and others},
  title   = {{MCP4EDA}: {LLM}-Powered Model Context Protocol {RTL}-to-{GDSII} Automation with Backend Aware Synthesis Optimization},
  journal = {arXiv:2507.19570},
  year    = {2025}
}

@inproceedings{allam2025asicagent,
  author    = {A. Allam and Y. Mansour and M. Shalan},
  title     = {{ASIC-Agent}: An Autonomous Multi-Agent System for {ASIC} Design with Benchmark Evaluation},
  booktitle = {Proc. IEEE ICLAD},
  year      = {2025}
}

@article{zhou2026closerbench,
  author  = {P. Zhou and Z. Chen and C. Li and H. Gao and K. Chang and Z. Qu and Y. Wang},
  title   = {{CLOSER-Bench}: Evaluating Budgeted Cross-Stage Design Closure for Hardware Agents},
  journal = {arXiv:2607.16632},
  year    = {2026}
}

@misc{snyder2013verilator,
  author       = {W. Snyder},
  title        = {{Verilator}: Open Simulation Growing Up},
  howpublished = {DVClub Bristol, presentation slides},
  month        = jan,
  year         = {2013},
  url          = {https://verilator.org/papers/Verilator_Open_Simulation_DVClub13_pres.pdf}
}

@article{williams2002icarus,
  author  = {S. Williams and M. Baxter},
  title   = {{Icarus Verilog}: Open-Source {Verilog} More Than a Year Later},
  journal = {Linux J.},
  year    = {2002}
}

@inproceedings{wolf2013yosys,
  author    = {C. Wolf and J. Glaser},
  title     = {{Yosys}---A Free {Verilog} Synthesis Suite},
  booktitle = {Proc. Austrochip},
  pages     = {47--52},
  year      = {2013}
}

@misc{popoloski2023slang,
  author       = {M. Popoloski},
  title        = {{slang}: {SystemVerilog} Language Services},
  howpublished = {\url{https://github.com/MikePopoloski/slang}},
 
}

@misc{cherry2019opensta,
  author       = {J. Cherry},
  title        = {{OpenSTA}: Parallax Static Timing Analyzer},
  howpublished = {\url{https://github.com/parallaxsw/OpenSTA}},
 
}

@inproceedings{ajayi2019openroad,
  author    = {T. Ajayi and others},
  title     = {Toward an Open-Source Digital Flow: First Learnings from the {OpenROAD} Project},
  booktitle = {Proc. ACM/IEEE DAC},
  year      = {2019}
}

@inproceedings{stine2007freepdk,
  author    = {J. E. Stine and others},
  title     = {{FreePDK}: An Open-Source Variation-Aware Design Kit},
  booktitle = {Proc. IEEE MSE},
  pages     = {173--174},
  year      = {2007}
}

@misc{ihp2024openpdk,
  author       = {{IHP GmbH}},
  title        = {{IHP-Open-PDK}: 130\,nm {BiCMOS} Open Source Process Design Kit ({SG13G2})},
  howpublished = {\url{https://github.com/IHP-GmbH/IHP-Open-PDK}},
 
}

@inproceedings{nam2005ispd,
      author    = {Nam, Gi-Joon and Alpert, Charles J. and Villarrubia, Paul and Winter, Bruce and Yildiz, Mehmet},
      title     = {The {ISPD2005} Placement Contest and Benchmark Suite},
      booktitle = {Proceedings of the International Symposium on Physical Design (ISPD)},
      pages     = {216--220},
      year      = {2005}
    }

@inproceedings{nam2008ispd,
      author    = {Nam, Gi-Joon and Sze, Cliff and Yildiz, Mehmet},
      title     = {The {ISPD} Global Routing Benchmark Suite},
      booktitle = {Proceedings of the International Symposium on Physical Design (ISPD)},
      pages     = {156--159},
      year      = {2008}
    }

@inproceedings{sze2009ispd,
  author    = {Sze, Cliff N. and Restle, Phillip J. and Nam, Gi-Joon and Alpert, Charles J.},
  title     = {{ISPD2009} Clock Network Synthesis Contest},
  booktitle = {Proceedings of the International Symposium on Physical Design (ISPD)},
  pages     = {149--150},
  year      = {2009},
  doi       = {10.1145/1514932.1514965}
}

@inproceedings{kim2015iccad,
      author    = {Kim, Myung-Chul and Hu, Jin and Li, Jiajia and Viswanathan, Natarajan},
      title     = {{ICCAD-2015} {CAD} Contest in Incremental Timing-Driven Placement and Benchmark Suite},
      booktitle = {Proceedings of the IEEE/ACM International Conference on Computer-Aided Design (ICCAD)},
      pages     = {921--926},
      year      = {2015}
    }

@article{wang2026rtlbenchmt,
      author  = {Wang, Jing and Liu, Shang and Zhou, Hangan and Xie, Zhiyao},
      title   = {{RTL-BenchMT}: Dynamic Maintenance of {RTL} Generation Benchmark Through Agent-Assisted Analysis and Revision},
      journal = {arXiv preprint arXiv:2605.15537},
      year    = {2026}
    }

@article{hsin2026evolve,
      author  = {Hsin, Wei-Po and Deng, Ren-Hao and Hsieh, Yao-Ting and Huang, En-Ming and Hung, Shih-Hao},
      title   = {{EvolVE}: Evolutionary Search for {LLM}-based {Verilog} Generation and Optimization},
      journal = {arXiv preprint arXiv:2601.18067},
      year    = {2026}
    }

@misc{chipagents2025report,
  author       = {{ChipAgents}},
  title        = {{ChipAgents}: The Agentic Foundation for Semiconductor Design},
  howpublished = {\url{https://chipagents.ai/}},
 
}

\end{document}